\documentclass[twocolumn]{aastex701}
\received{ }
\revised{ }
\accepted{ }

\begin{document}

\title{Fallback-Triggered Reconnection Drives Coronal Mass Ejections on II~Pegasi}

\affiliation{International Centre of Supernovae (ICESUN), Yunnan Key Laboratory of Supernova Research, Yunnan Observatories, Chinese Academy of Sciences, Kunming 650216, China}
\affiliation{Yunnan Observatories, Chinese Academy of Sciences, Kunming 650216, China}

\author[orcid=0000-0002-3534-1740]{Dongtao Cao}
\affiliation{International Centre of Supernovae (ICESUN), Yunnan Key Laboratory of Supernova Research, Yunnan Observatories, Chinese Academy of Sciences, Kunming 650216, China}
\affiliation{Key Laboratory for the Structure and Evolution of Celestial Objects, Chinese Academy of Sciences, Kunming 650216, China}
\email[show]{dtcao@ynao.ac.cn}  

\author[orcid=0009-0004-3025-3444]{Shenghong Gu}
\affiliation{Yunnan Observatories, Chinese Academy of Sciences, Kunming 650216, China}
\affiliation{Key Laboratory for the Structure and Evolution of Celestial Objects, Chinese Academy of Sciences, Kunming 650216, China}
\email[show]{shenghonggu@ynao.ac.cn}

\correspondingauthor{Dongtao Cao, Shenghong Gu}

\begin{abstract}
Stellar coronal mass ejections (CMEs) play key roles in stellar evolution and planetary habitability. On the Sun, CMEs typically originate from preexisting prominences or filaments, while materials condensed via the evaporation--condensation process have only been observed to remain confined or fall back as rain---never to trigger reconnection or drive eruptions. Here, we present high-resolution spectroscopic observations of II~Pegasi (II~Peg) obtained by the NARVAL, which captured successive sequences of loop-top condensation, gravitational fallback, and subsequent ejection, associated with stellar flares. Three successive flares originating from the same active region exhibited similar early phase spectral evolution but diverged into distinct final outcomes. Two flares developed to show blueshifted emission in the H${\alpha}$ line, with maximum velocities reaching 1.7 and 1.07 times the stellar surface escape velocity (306~km~s\(^{-1}\)), indicating mass ejections. In contrast, the third flare exhibited a redshifted emission feature in the H${\alpha}$ line, signifying a confined event. We interpret these contrasting behaviors within an impact-triggered magnetic reconnection framework, in which the final trajectory---eruptive or confined---is set by whether the newly reconnected field lines open outward or remain closed. Our studies show that stellar CMEs can arise directly from coronal condensations that fall back, trigger reconnection, and are subsequently ejected, revealing a previously unrecognized eruption pathway.
\end{abstract}


\section{Introduction}\label{sec1}
Stellar coronal mass ejections (CMEs) profoundly influence stellar evolution \citep{Aarnio2012,Osten2015} and planetary habitability \citep{Airapetian2016,Cherenkov2017,Hazra2022}. Stellar CME candidates are currently identified primarily through chromospheric line asymmetries---most notably in the H$\alpha$---interpreted as signatures of erupting prominences or filaments \citep[e.g.,][]{Houdebine1990,Cao2024,Cao2025,Cao2025ApJ}, analogous to the behavior of bright cores of solar CMEs \citep{Schmieder2013}.

In the solar corona, condensations formed via the evaporation--condensation processes frequently descend toward the photosphere as coronal rain \citep{Zhou2025}. Despite extensive observational evidences, these downflowing materials have never been observed to initiate magnetic reconnection or trigger subsequent eruptions in the same event. Instead, solar CMEs are generally understood to arise from the eruptions of preexisting prominences or filaments \citep{Schmieder2013}. Consequently, a causal pathway linking fallback materials to reconnection-driven ejections remains unobserved in the solar context. Whether this absence reflects a genuine physical threshold or merely the relatively weak magnetic field in the solar corona remains unclear. The extreme magnetic environment of the active RS~CVn-type star II~Pegasi (II~Peg) offers a natural laboratory in which this process may occur and become observable.

II~Peg consists of a K2~IV primary component and an unseen companion with an orbital period of about 6.7 days \citep{Berdyugina1998}. It exhibits frequent and energetic flares \citep{Rodono1987,Doyle1991,Siwak2010} and has yielded multiple stellar CME candidates detected by spectroscopy \citep{Cao2024,Cao2025ApJ}. It is therefore an ideal target for tracing the origin of stellar CME materials.

Here, we analyze optical spectra of II~Peg that capture the successive dynamical sequences---from condensation, through gravitational fallback, to final ejection---presenting the first spectroscopic link between coronal condensation and stellar CME mass supply. 
\section{Data and analysis}\label{sec2}
Spectra of II~Peg were obtained with the NARVAL \'echelle spectropolarimeter at the 2 m T\'elescope Bernard Lyot (\(R \sim 65,000\), 3700--10500 \AA) \citep{Auriere2003}. All data were downloaded from the PolarBase \citep{Petit2014} as reduced and normalized spectra. We renormalized the regions of interest using the IRAF package to improve the continuum definition.

Table~\ref{tab1} lists the observing date, HJD, and orbital phase for each spectrum. The phases were calculated using the ephemeris \( \mathrm{HJD} = 2,449,582.9268 + 6.724333 \times E \) from \citet{Berdyugina1998}, where phase~0 corresponds to the primary conjunction of the binary system. For each NARVAL observation, four individual subexposures were coadded to produce a single spectrum. The observing log reports information only for these coadded spectra.

\begin{figure*}
\centering
\includegraphics[width=17cm,height=7cm]{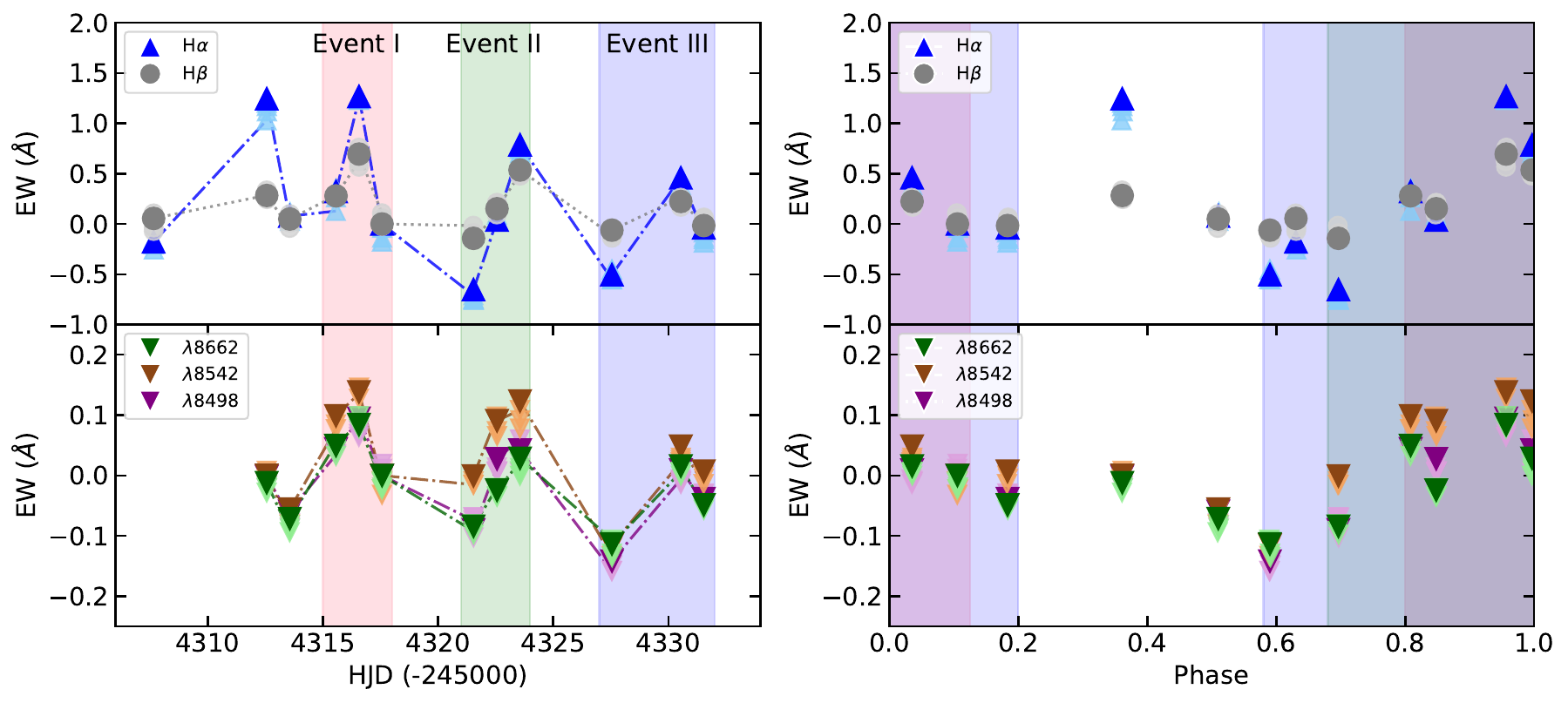}
\caption{Measurements of the EWs of the residual H${\alpha}$, H${\beta}$, and $\mbox{Ca~{\sc ii}}$ IRT ($\lambda$8498, $\lambda$8542, $\lambda$8662) line profiles vs. HJD (left panel) and orbital phase (right panel). Different colors represent distinct chromospheric activity indicators. Measurements derived from the coadded spectra are shown in darker colors, while those from the individual subexposures are shown in lighter colors of the same hue, illustrating the consistency of the EW measurements across the subexposures. The shaded colored regions in both panels mark the three successive flare events (Event~I, II, and III).}
\label{Fig1}
\end{figure*}

\begin{deluxetable}{ccc}
\tablenum{1}
\tablecaption{Observing Information of II~Peg\label{tab1}}
\tablewidth{\linewidth}
\setlength{\tabcolsep}{10pt} 
\tablehead{
\colhead{Date} & \colhead{HJD} & \colhead{Phase}
}
\startdata
\hline
2007-07-26 & 2454307.6484 & 0.6305  \\
2007-07-31 & 2454312.5611 & 0.3611  \\
2007-08-01 & 2454313.5627 & 0.5101  \\
2007-08-03 & 2454315.5689 & 0.8084  \\
2007-08-04 & 2454316.5651 & 0.9566  \\
2007-08-05 & 2454317.5671 & 0.1056  \\
2007-08-09 & 2454321.5401 & 0.6964  \\
2007-08-10 & 2454322.5599 & 0.8481  \\
2007-08-11 & 2454323.5598 & 0.9968  \\
2007-08-15 & 2454327.5500 & 0.5902  \\
2007-08-18 & 2454330.5424 & 0.0352  \\
2007-08-19 & 2454331.5381 & 0.1832  \\
\hline
\enddata
\end{deluxetable}
To isolate flare-induced spectral changes, we adopted the coadded spectrum from 2007 August 5 as a reference. This spectrum was selected for its absence of flare signatures, weak chromospheric emission, and symmetric line profiles, especially the H$\alpha$. After correcting all spectra to a common velocity frame, subtracting it from each spectrum yielded residual spectra containing flare-related enhancements and line asymmetries. From these residuals we measured the equivalent widths (EWs) of the H$\alpha$, H$\beta$, and Ca~{\sc ii} IRT lines. Figure~\ref{Fig1} shows their temporal evolution against HJD and orbital phase. To isolate the individual velocity components, we fitted the residual H$\alpha$ and H$\beta$ profiles with multi-Gaussian functions. For each fitted component, the bulk velocity represents the centroid velocity, and the maximum velocity is estimated as $V_{\rm max} = V_{\rm bulk} \pm 2\sigma$, where $\sigma$ is the standard deviation of the fitted Gaussian profile. This $2\sigma$ extent corresponds to the outermost velocity at which the signal remains clearly detectable above the noise in the spectra.
\begin{figure*}
\centering
\includegraphics[width=8.75cm,height=6.0cm]{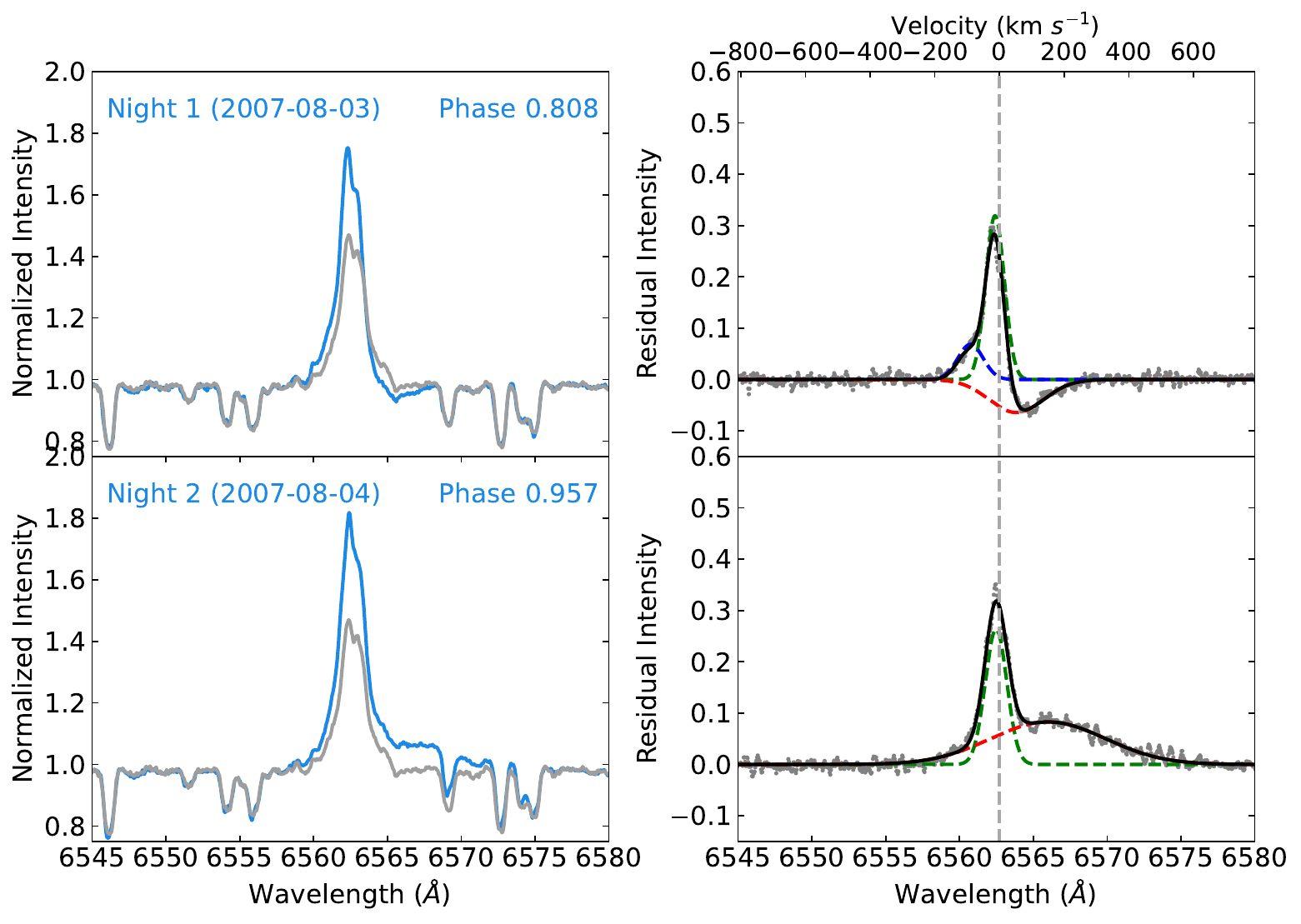}
\includegraphics[width=8.75cm,height=6.0cm]{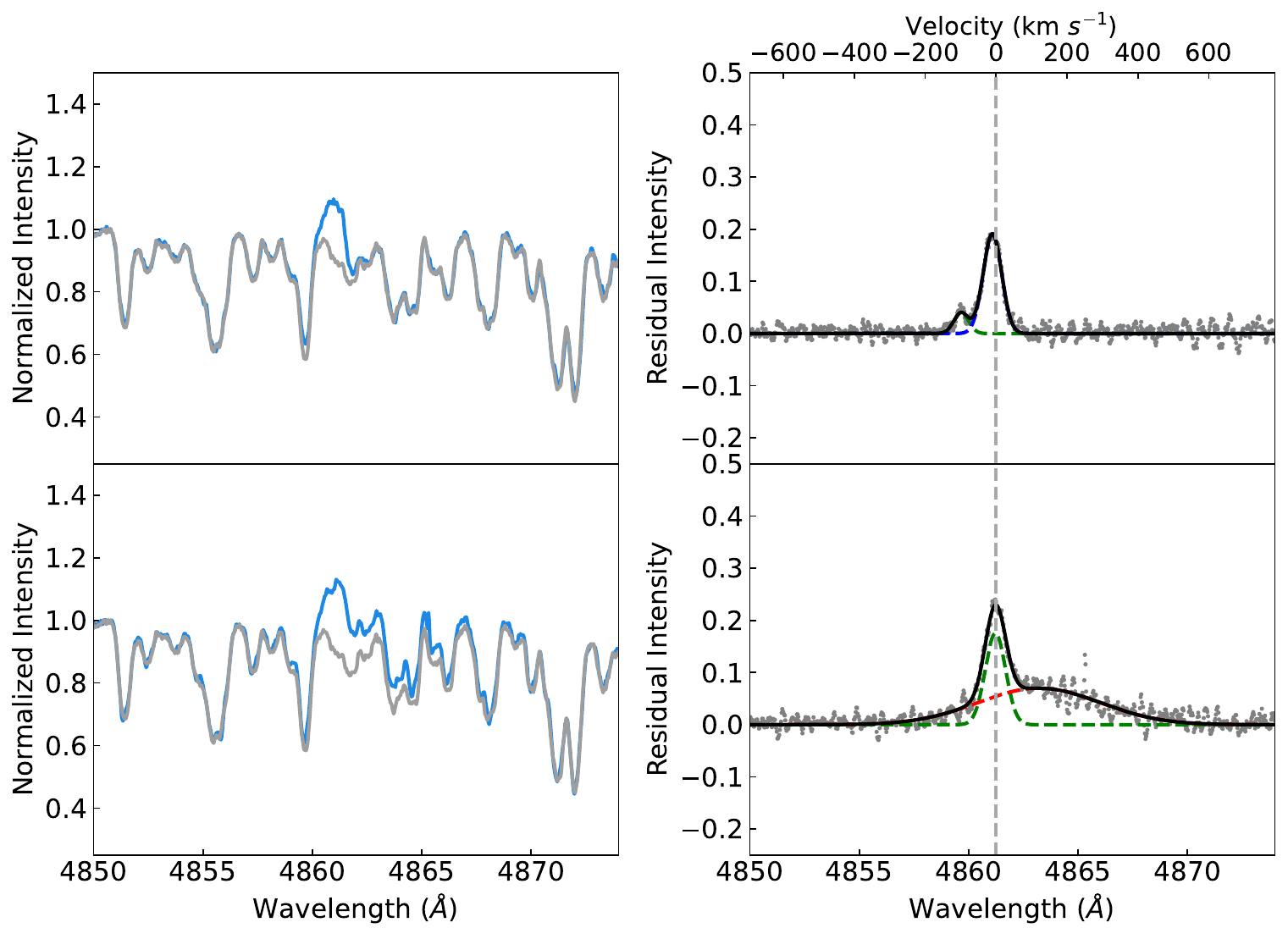}
\includegraphics[width=8.75cm,height=8.75cm]{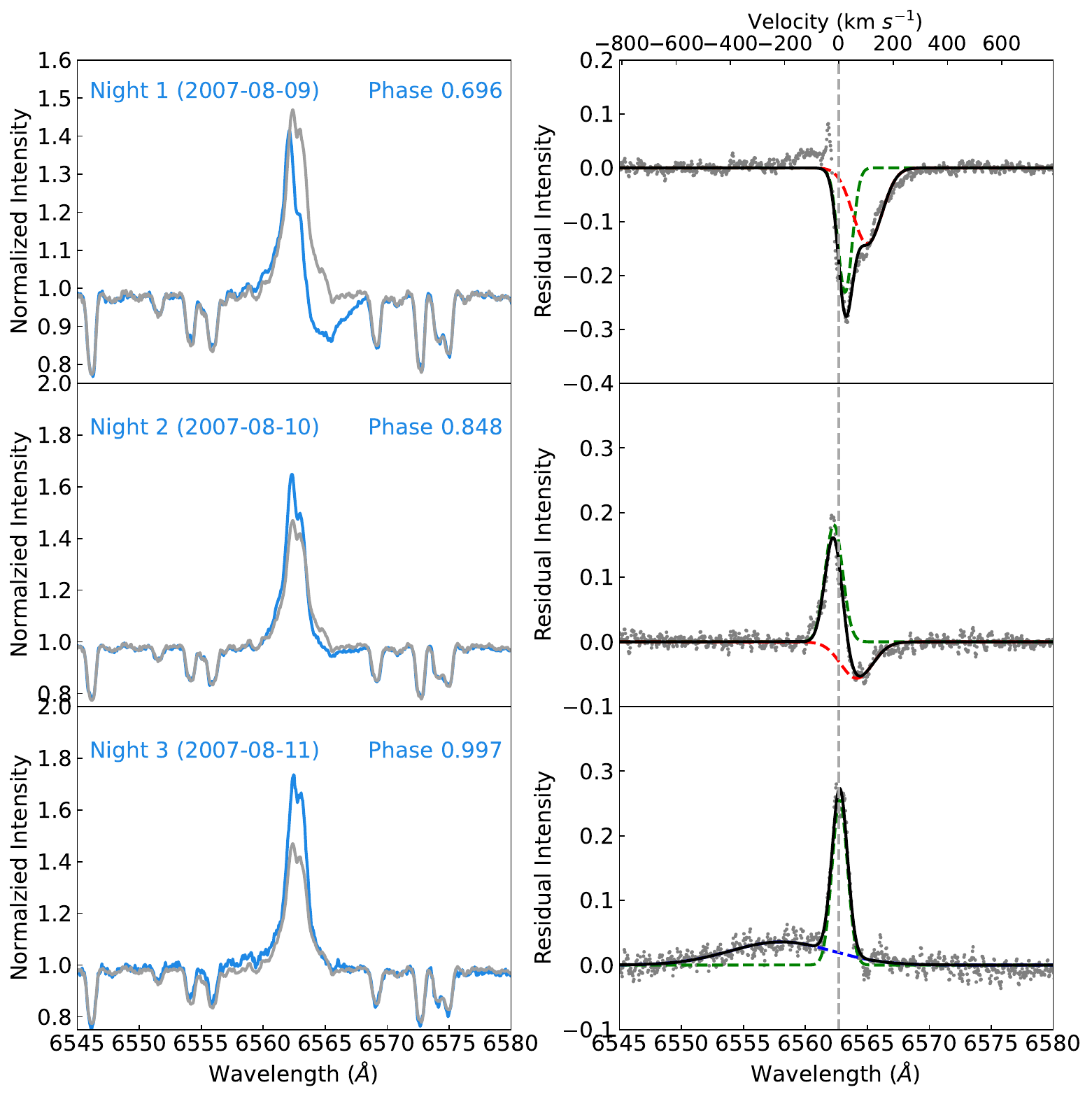}
\includegraphics[width=8.75cm,height=8.75cm]{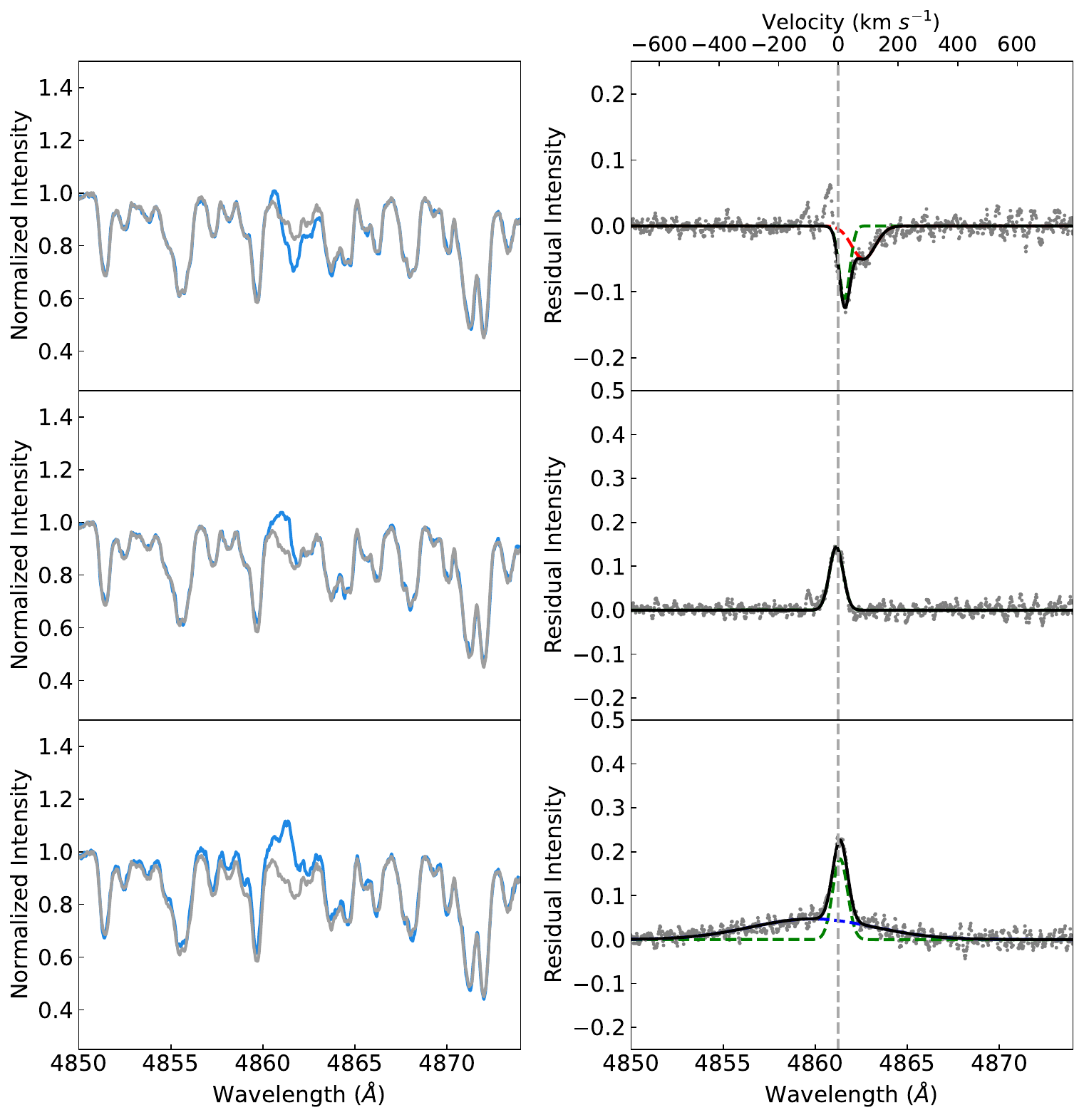}
\includegraphics[width=8.75cm,height=6.0cm]{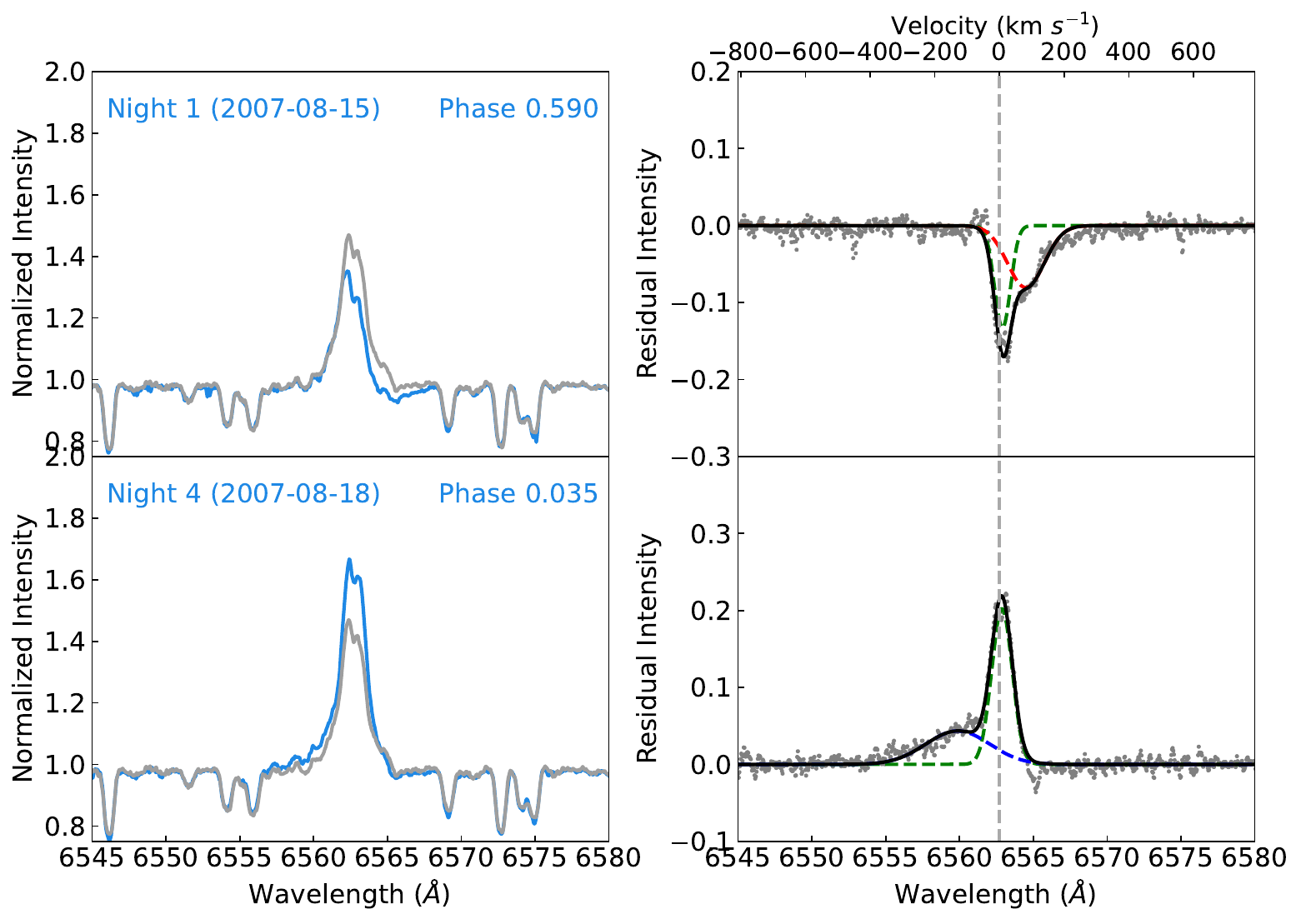}
\includegraphics[width=8.75cm,height=6.0cm]{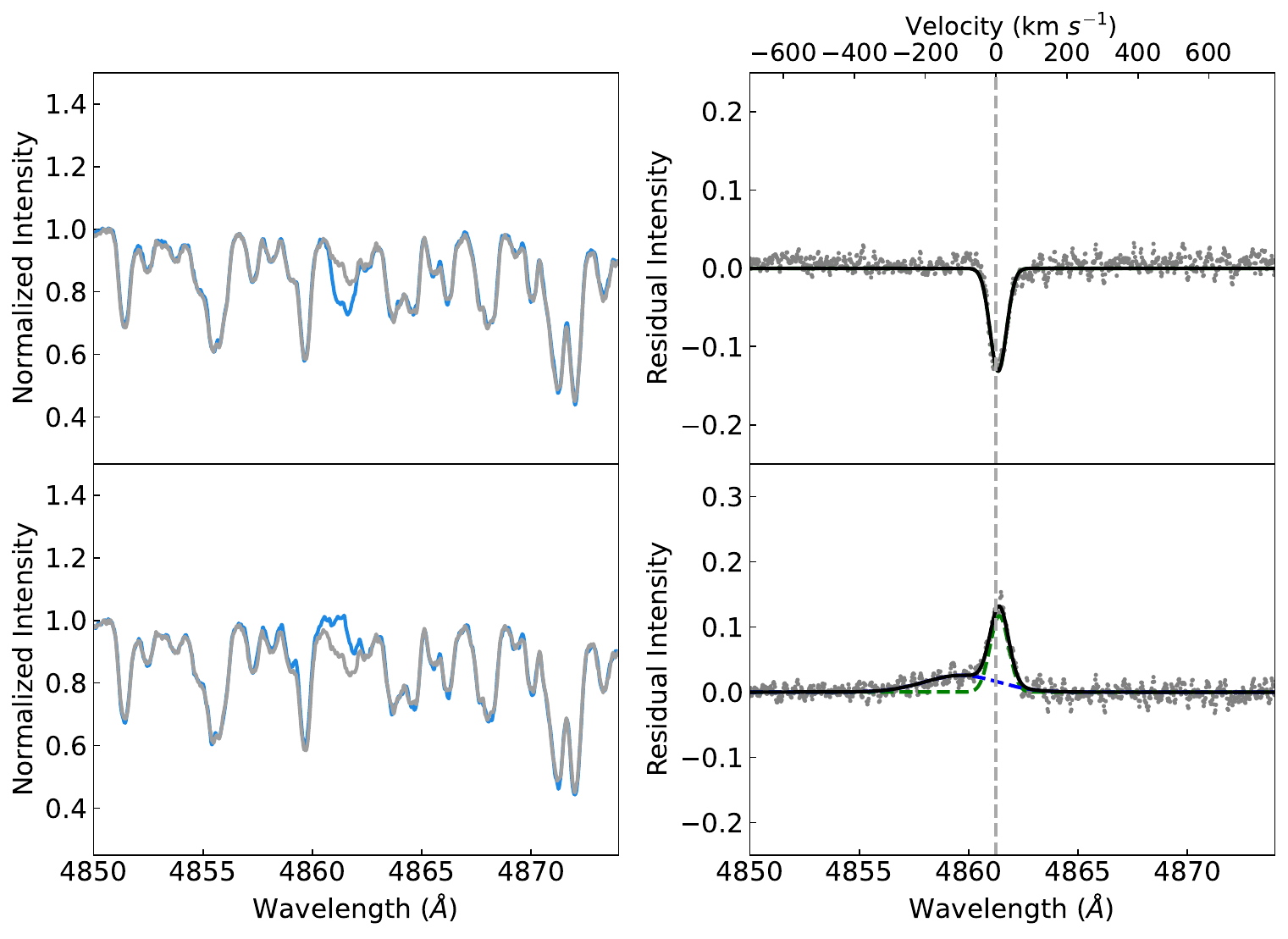}
\caption{The H$\alpha$ (left two columns) and H$\beta$ (right two columns) line profiles for the three flare events. Columns (1) and (3) show the observed spectra (royal blue) with the reference spectrum overplotted (gray), while Columns (2) and (4) show the residual spectra (gray dots) after subtraction of the reference, along with multi-Gaussian fits (dashed lines). The rows correspond to the multinight evolution of Event~I (top), Event~II (middle), and Event~III (bottom), with observing dates and orbital phases labeled.}
\label{Fig2}
\end{figure*}
\section{Results}\label{sec3}
We identified three events with enhanced chromospheric emission, during which the H\(\alpha\), H\(\beta\), and Ca~{\sc ii} IRT lines exhibited enhanced emission (see Figure~\ref{Fig1}). Moreover, the He~{\sc i}~D$_3$ line---a well-known flare diagnostic---exhibited different features throughout the three events. The H\(\alpha\) and H\(\beta\) line profiles for the three events are shown in Figure~\ref{Fig2}. Notably, distinct types of H\(\alpha\) and H\(\beta\) asymmetric emission were detected near the peak of each event. These profiles were observed at closely similar phases of 0.957, 0.997, and 0.035, separated by approximately one orbital cycle each. Although their final outcomes differ, the three events share a similar early phase spectral evolution.

Event~I was observed over three consecutive nights, covering the rise, peak, and subsequent quiescent state, as traced by the variation of the EWs of the H$\alpha$, H$\beta$, and Ca~{\sc ii} IRT lines.

\noindent\textbf{Night 1 (2007 August 3):} The residual H$\alpha$ profile displayed a redshifted absorption component at $\sim$55~km~s$^{-1}$, accompanied by bright central emission and a weak blueshifted emission component. No corresponding absorption was detected in the H$\beta$ line. The He~{\sc i}~D$_3$ line appeared prominently in emission.

\noindent\textbf{Night 2 (2007 August 4):} The redshifted absorption and blueshifted emission vanished, replaced by a prominent redshifted emission component with a bulk velocity of $\sim$150~km~s$^{-1}$ and a maximum velocity of $\sim$500~km~s$^{-1}$. The H$\beta$ line simultaneously displayed a similar redshifted emission feature, with a bulk velocity of $\sim$121~km~s$^{-1}$ and a maximum velocity of $\sim$465~km~s$^{-1}$. The He~{\sc i}~D$_3$ line remained in emission.

\noindent\textbf{Night 3 (2007 August 5):} The residual H$\alpha$ and H$\beta$ profiles exhibited no asymmetric features, and the emission was considerably weaker than that of previous nights. The He~{\sc i}~D$_3$ line emission was no longer detectable. The spectrum from this night was therefore selected as the reference for the subtraction procedure described in Section~\ref{sec2}.

Event II was observed on three consecutive nights. The steady increase in the EWs of the H$\alpha$, H$\beta$, and Ca~{\sc ii} IRT lines confirms that all three spectra were obtained during the rising phase and near the peak of the flare.

\noindent\textbf{Night 1 (2007 August 9):} The residual H$\alpha$ profile exhibited a clear two-component absorption structure: a relatively narrow component centered near the line core at $\sim$23~km~s$^{-1}$, and a broader component located in the red wing at $\sim$105~km~s$^{-1}$. Concurrently, the H$\beta$ line displayed a similar two-component absorption pattern, with velocities of $\sim$21 and $\sim$84~km~s$^{-1}$, respectively. The He~{\sc i}~D$_3$ line exhibited weak emission feature accompanied by a redshifted absorption.

\noindent\textbf{Night 2 (2007 August 10):} The central absorption component disappeared, and the line center transitioned to emission. Only a single redshifted absorption component persisted, with its velocity decreasing to $\sim$65~km~s$^{-1}$ and its depth substantially diminished. No corresponding absorption feature was detected in the H$\beta$ line. The He~{\sc i}~D$_3$ line behaved similarly to the previous night, but with stronger emission and weaker absorption.

\noindent\textbf{Night 3 (2007 August 11):} The residual H$\alpha$ profile displayed a central emission component accompanied by a strong blueshifted emission feature, characterized by a bulk velocity of $\sim$$-$182~km~s$^{-1}$ and a maximum velocity reaching $\sim$$-$522~km~s$^{-1}$. The H$\beta$ line exhibited a similarly blueshifted emission component, with a bulk velocity of $\sim$$-$87~km~s$^{-1}$ and a maximum velocity of $\sim$$-$497~km~s$^{-1}$. The He~{\sc i}~D$_3$ line displayed obvious emission.

Event~III had a longer duration, but data from the second and third nights were unavailable.

\noindent\textbf{Night 1 (2007 August 15):} The residual H$\alpha$ profile again exhibited a two-component absorption structure: a narrow core component centered at $\sim$9~km~s$^{-1}$ and a redshifted component at $\sim$82~km~s$^{-1}$. This morphology closely resembled that observed during the first night of Event~II, albeit with slightly lower velocities. In contrast, the H$\beta$ line displayed only a single absorption feature. The He~{\sc i}~D$_3$ line was dominated by absorption, as the emission component was relatively weak and overwhelmed by the strong redshifted absorption inferred from the H$\alpha$ line.

\noindent\textbf{Night 4 (2007 August 18):} The residual H$\alpha$ profile showed a central emission peak accompanied by a blueshifted component, with bulk and maximum velocities of $\sim$$-129$ and $\sim$$-327$~km~s$^{-1}$, respectively. Similarly, the H$\beta$ profile exhibited a blueshifted emission component, reaching bulk and maximum velocities of $\sim$$-99$ and $\sim$$-304$~km~s$^{-1}$. The He~{\sc i}~D$_3$ line remained in emission.
\section{Discussion and Conclusions}\label{sec4}
The peaks of the three events occurred at tightly clustered phases---0.957, 0.997, and 0.035---spanning only $\sim$0.08 cycles. These phases are close to the primary conjunction of the system. Zeeman--Doppler imaging (ZDI) maps \citep{Kochukhov2013}, obtained during 2007 July 19--28 which overlapped with the period of our employed observing campaign, revealed an active region at these phases, situated between regions of opposite magnetic polarity---the site of maximum magnetic shear and free magnetic energy \citep{Schrijver2009}. Taken together, the narrow phase interval and the presence of the active region at these phases strongly suggest a common origin in a single, persistent giant active region. Although starspot umbrae were predominantly confined to latitudes of $30^\circ$--$60^\circ$, the large-scale photospheric magnetic field extended above $60^\circ$, implying that the overlying magnetic loops were anchored at high latitudes. Given II Peg's orbital inclination of $\sim$60$^\circ$, such high-latitude magnetic structures remain continuously visible on the stellar disk throughout rotation, naturally accounting for the multinight visibility of each event. All three events were observed under nearly identical viewing geometries, yet exhibited distinct asymmetric line-profile characteristics.

The smooth variation of the EWs vs. phase seems consistent with rotational modulation of a persistent active region. However, the line-profile morphologies cannot be explained by rotational modulation of a single magnetic structure, such as a large prominence. First, if the absorption features arose from a prominence corotating with the star, their line-of-sight velocities would be bounded by $\pm$$v\sin i$ ($v\sin i \approx 21.6$~km~s$^{-1}$), and the rotational modulation of a single magnetic structure should produce similar spectral signatures at similar phases. In contrast, the observed redshifted absorption reached 55--105~km~s$^{-1}$, and the three events showed different terminal flow directions at nearly identical phases (0.957, 0.997, and 0.035): Event~I ended in redshifted emission at $\sim$500~km~s$^{-1}$, whereas Events~II and~III ended in blueshifted emission up to $-520$ and $-327$~km~s$^{-1}$, respectively. A single magnetic structure at similar phases would be expected to produce results with the same direction. Second, each event exhibited the He~{\sc i} D$_3$ emission with different features, indicating several flare activities. We can directly verify the return to quiescence during Event~I, where the third-night spectrum was adopted as the reference precisely because the emission had subsided; for Events~II and~III, the gaps in nightly sampling prevent an equally direct check. We therefore conclude that these events are independent flare events within the same persistent active region, not results from rotational modulation of a single structure, and that the observed spectral sequences are associated with these flares.

The same spectral sequence had been independently identified in additional epochs (see the example in the Appendix~\ref{app:other}), confirming its recurrent nature. We propose a two-step magnetic reconnection scenario: an initial reconnection episode drives the early spectral evolution, while a subsequent, impact-triggered reconnection determines the final outcome.

\begin{figure*}
\centering
\includegraphics[width=15.1cm,height=8.5cm]{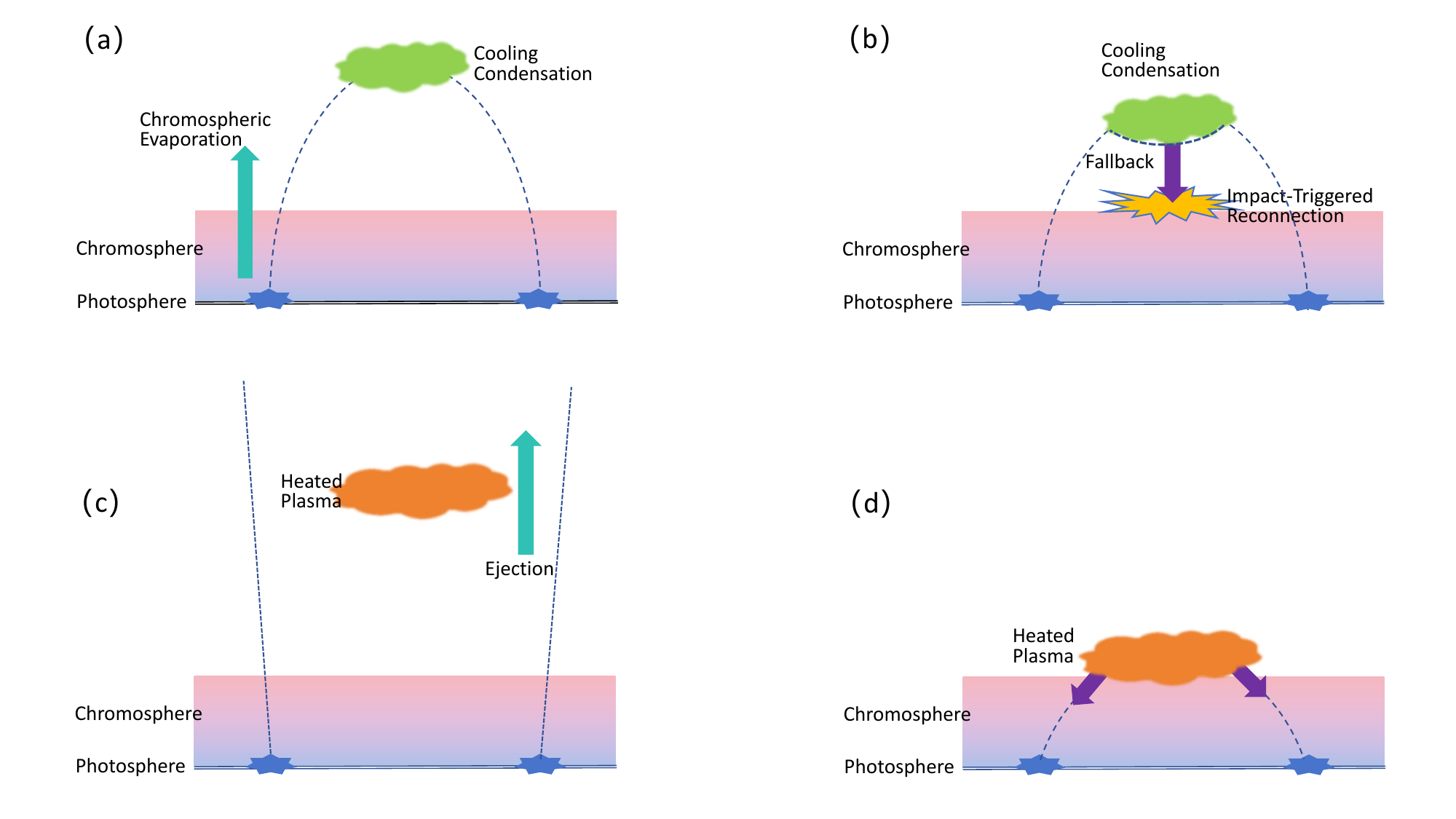}
\caption{Physical scenario of the fallback-triggered reconnection. (a) Chromospheric evaporation and condensation at the loop apex. (b) The cool condensation falls back and compresses the chromosphere, triggering the second reconnection. (c) Weak confinement allows the reconnected field lines to open outward, leading to ejection. (d) Strong confinement keeps the lines closed, forcing the materials inward.}
\label{Fig4}
\end{figure*}

The first reconnection follows the standard CSHKP model \citep{Carmichael1964, Sturrock1966, Hirayama1974, Kopp1976}. As illustrated in Figure~\ref{Fig4}(a), this reconnection can drive chromospheric evaporation, leading to plasma accumulation at the loop apex; there, thermal instability initiates radiative cooling and subsequent condensation into a dense, localized plug---the evaporation--condensation process, which was theoretically established \citep{Antiochos1991, Antiochos1999b} and directly observed in solar flare loops \citep[e.g.][]{Liu2012, Li2021a, Yang2021}, as reviewed by \citet{Zhou2025}. The overlying magnetic loop expands in response to the energy release, thereby compressing the cooled plug against the confining magnetic field above. This compression fragments the plug into two distinct components: a quasi-stationary upper segment and a forced downflow along the loop leg---giving rise to the two-component H$\alpha$ absorption observed during the first nights of Events~II and~III. The higher red-wing velocity in Event~II ($\sim$105~km~s$^{-1}$ versus $\sim$82~km~s$^{-1}$ in Event~III) reflects stronger compression, consistent with its larger released magnetic energy budget. Notably, the H$\beta$ line exhibits two-component absorption exclusively in Event~II. When the magnetic energy release ceases, the loop relaxes and the forced downflow transitions to gravity-dominated infall. This is observed in Event~II's second night as a single redshifted absorption at $\sim$65~km~s$^{-1}$---reduced from $\sim$105~km~s$^{-1}$---with significantly shallower depth and the H$\beta$ entirely absent. In contrast, Event~I shows no two-component absorption, indicating that the initial compression phase was suppressed by stronger overlying magnetic confinement; nonetheless, the condensed materials still underwent gravitational fallback, producing a single redshifted H$\alpha$ absorption at $\sim$55~km~s$^{-1}$, with no detectable H$\beta$ absorption. A brief two-component phase might occur between our nightly observations; however, the rapid evolution---from absorption to emission within two nights, versus three nights for Event~II---is consistent with a higher Alfv\'{e}n speed expected under stronger magnetic confinement. The reduced speed and depth, together with the disappearance of the H$\beta$ absorption, reflect the relaxation of the magnetic loop and diffusion of the cool materials during gravitational fallback. The lack of H$\beta$ absorption during these fallback phases---arising from its lower oscillator strength and higher excitation energy relative to the H$\alpha$---provides a more stringent upper limit on the column density of the cool absorbing materials than the H$\alpha$ alone.

The abrupt spectral changes provide strong evidence for the second, impact-triggered magnetic reconnection. In Event~I, the $\sim$55~km~s$^{-1}$ redshifted absorption was replaced by a strong redshifted emission with a bulk velocity of $\sim$150~km~s$^{-1}$ and a maximum velocity of $\sim$500~km~s$^{-1}$, indicating significant plasma heating while preserving inward motion. In Event~II, the $\sim$65~km~s$^{-1}$ redshifted absorption reversed to a blueshifted emission with a bulk velocity of $\sim$$-182$~km~s$^{-1}$ and a maximum velocity of $\sim$$-520$~km~s$^{-1}$; similarly, in Event~III, the initial redshifted absorption was replaced by a blueshifted emission with a bulk velocity of $\sim$$-129$~km~s$^{-1}$ and a maximum velocity of $\sim$$-327$~km~s$^{-1}$, indicating intense heating and a complete reversal of plasma flow direction from inward to outward. Such dramatic spectral reversals and velocity transitions cannot be explained by gravitational forces alone and are most naturally attributed to an explosive energy release driven by magnetic reconnection triggered by the impacting downflow---analogous to the impact-induced chromospheric brightenings observed in solar failed filament eruptions \citep{LiDing2017}, but here the impact energy was sufficient to drive reconnection. Thermal conduction may contribute to the heating, but it cannot account for the velocity jumps or the velocity reversal. Through this reconnection process, plasma is redirected onto newly formed magnetic field lines; the subsequent relaxation of magnetic tension along these lines provides the acceleration mechanism. The ultimate plasma trajectory is determined by the topology of these reconnected field lines: open field lines lead to ejection, whereas closed field lines result in confinement. In Events~II and~III, the presence of two-component absorption indicates weak confinement, allowing the lines to open and eject materials with maximum velocities of $\sim$$-520$ and $\sim$$-327$~km~s$^{-1}$ (1.7 and 1.07 times the stellar escape velocity of 306~km~s\(^{-1}\)) (Figure~\ref{Fig4}(c)). The observed velocities are lower limits to the true space speeds, and thus even the marginal projected excess of Event~III favors possible escape. In Event I, the absence of a two-component spectral signature—even accounting for a possible brief interval between nightly observations—indicates a strong efficient magnetic confinement. The field lines remain closed, driving downward acceleration of plasma with a maximum velocity of $\sim$500~km~s$^{-1}$ (Figure~\ref{Fig4}(d)). Solar studies have revealed that magnetic reconnection between erupting filaments and ambient coronal fields can alter the magnetic topology of the corona \citep{vanDriel2014}; on the Sun, this produces only minor deflections, whereas the extreme magnetic fields of RS~CVn stars might amplify it into drastic velocity jumps. Applying the same methodology as \citet{Cao2024,Cao2025}, we estimate the minimum ejected mass to be $\sim$1.4$\times$10$^{20}$~g for Event~II and $\sim$8.5$\times$10$^{19}$~g for Event~III based on the H$\alpha$ asymmetric emission---the values fall within the characteristic mass range observed for solar CME and stellar CME candidates.

The three flare events collectively trace the evolution of a single active region over successive rotations. Event~I exemplifies a strongly confined state: the overlying magnetic field suppressed the initial splitting and prevented ejection, resulting in a confined eruption with redshifted emission reaching $\sim$500~km~s$^{-1}$. We suggest that this confined eruption substantially weakened the overlying field, enabling the eruptive state in Event~II only one rotation cycle later, where reconnected field lines opened outward and ejected materials at up to $\sim$$-522$~km~s$^{-1}$. Event~III represents a near-exhaustion state, with the maximum velocity dropping to $\sim$$-327$~km~s$^{-1}$. Both Event~II and Event~III exhibited blueshifted emission with maximum velocities exceeding the escape velocity of II~Peg, indicating mass ejection.

Our studies reveal a novel pathway to generate stellar CMEs: coronal condensations can fall back, trigger reconnection, and be ejected, rather than originating exclusively from preexisting prominences or filaments. The three events thus trace the full life cycle of the active region—from magnetic confinement and subsequent eruption to near-exhaustion—quantitatively documenting the progressive depletion of magnetic energy. Critically, this evolutionary sequence was observed in multiple independent events, confirming that this impact-triggered reconnection is not an isolated occurrence but a recurrent physical process. The observed spectral states---two-component absorption, single redshifted absorption, and final redshifted or blueshifted emission---each appears in at least one nightly spectrum and recurs across independent events. This recurrence alone indicates that these states are long-lived dynamical phases rather than transient fluctuations. A simple estimate can support this point. Taking the observed downflow velocities of $55$--$65$~km~s$^{-1}$ and a plausible range of loop lengths $L \sim (1$--$3)\,R_\star$, the characteristic fallback timescale is $t_{\rm fall} \sim L/v_{\rm down} \sim 10$--$30$~hr. Although the exact loop length is uncertain, any reasonable value places this timescale close to our night-to-night cadence. Both this timescale and the observed downflow velocities are consistent with the multihour to multiday timescales of solar prominence condensation, mass cycling, and coronal rain \citep{Zhou2025}. Given this timescale, the lack of variation among the four NARVAL subexposures within each night is expected. Although the current nightly observational cadence precludes resolution of the minute- to hour-scale dynamics of the triggering event, the reproducibility of the cycle provides robust empirical support for the underlying physical model and strongly motivates future high-cadence spectroscopic monitoring.

\begin{acknowledgments}
The authors thank the anonymous referee for the careful review and helpful suggestions, which led to improvements to our manuscript. This work is supported by the National Natural Science Foundation of China under grant No. 12288102. The present study is also financially supported by the National Natural Science Foundation of China under grant Nos. 10373023, 10773027, and U1531121, the Yunnan Fundamental Research Projects (grant Nos.~202201AT070186 and 202305AS350009), the Yunnan Revitalization Talent Support Program (Young Talent Project), International Centre of Supernovae (ICESUN), Yunnan Key Laboratory of Supernova Research (No. 202505AV340004), and the China Manned Space Program with grant No. CMS-CSST-2025-A15.
\end{acknowledgments}

\appendix
\section{Other Spectroscopic Evidence for the Recurrence of the Spectral Sequence}
\label{app:other}
\begin{figure*}
\centering
\includegraphics[width=8.75cm,height=6.0cm]{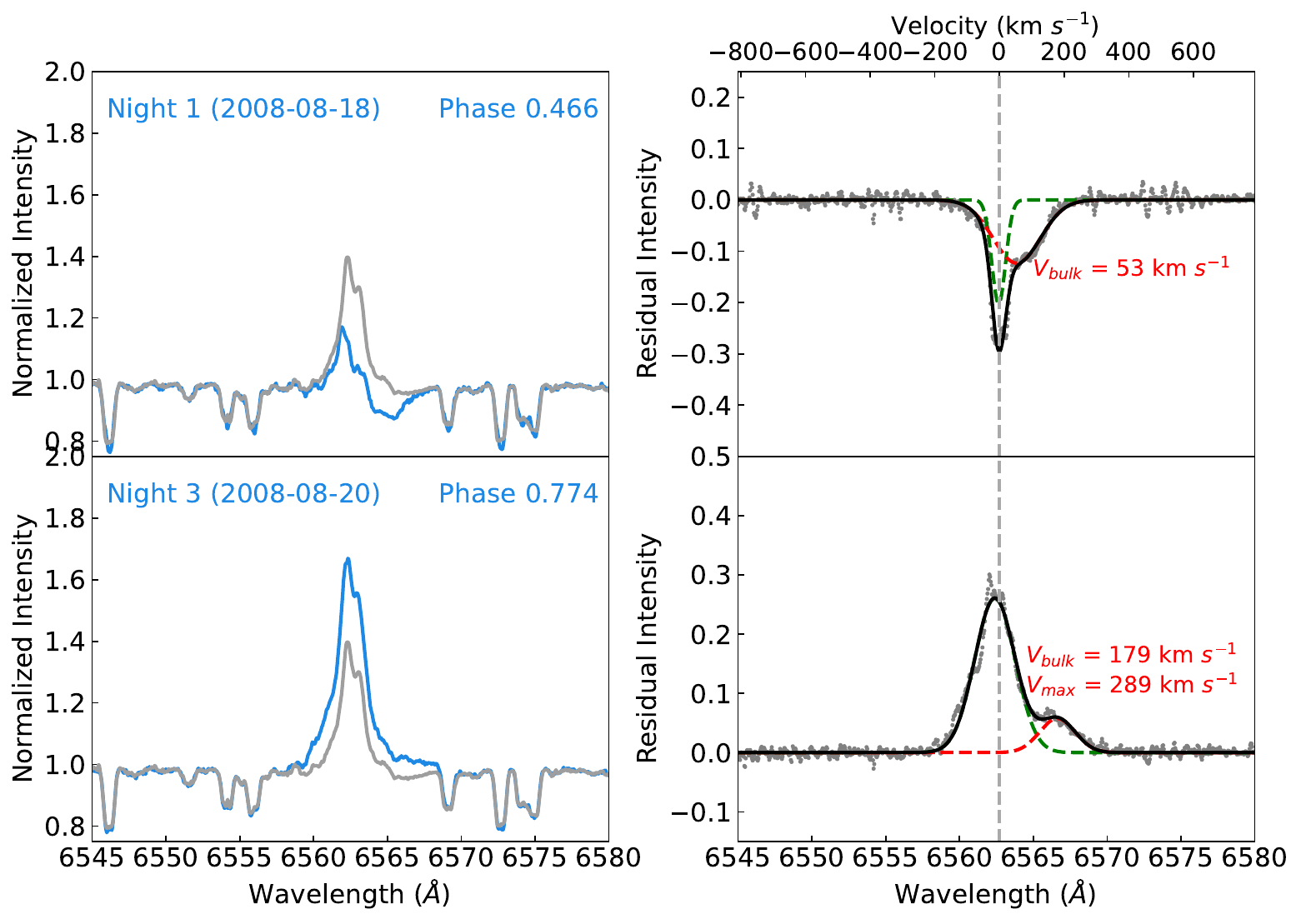}
\includegraphics[width=8.75cm,height=6.0cm]{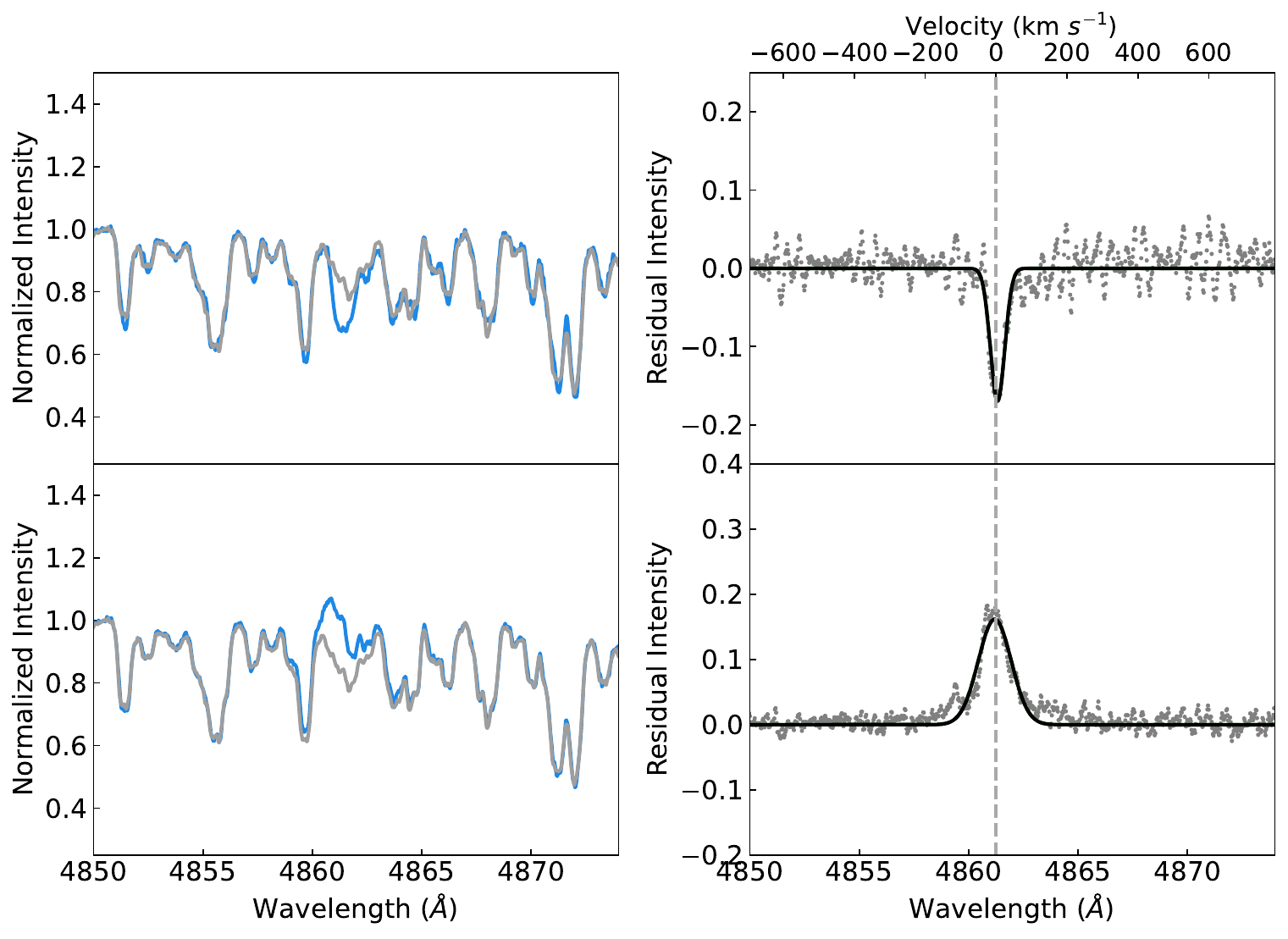}
\caption{Same as Figure~\ref{Fig2}, but for the additional H\(\alpha\) (left) and H\(\beta\) (right) spectra from other observational epochs.}
\label{Figa1}
\end{figure*}

The supporting H\(\alpha\) and H\(\beta\) spectra presented in Figure~\ref{Figa1} are derived from the same NARVAL/PolarBase archive as the main campaign (see Section~\ref{sec2}). These observations, obtained on 2008 August 18 and 20, were processed using the identical reference spectrum and residual subtraction method described in Section~\ref{sec2}. Although the multinight coverage is incomplete, the characteristic evolution from absorption to emission is clearly reproduced in the H$\alpha$ line, whereas the corresponding H\(\beta\) signatures are absent (see Section~\ref{sec4} for a discussion of possible reasons). This further confirms the recurrent nature of the impact-triggered reconnection mechanism on II~Peg. 

\bibliography{sample701}{}
\bibliographystyle{aasjournalv7}



\end{document}